\documentclass[letterpaper,twocolumn,10pt]{article}
\usepackage{usenix2019_v3}

\usepackage{tikz}
\usepackage{graphicx}
\usepackage{booktabs}
\usepackage{amsmath}
\usepackage{amssymb}
\usepackage{hyperref}
\usepackage{pervasives}

\newtheorem{theorem}{Theorem}
\newtheorem{corollary}{Corollary}
\theoremstyle{definition}
\newtheorem{definition}{Definition}

\begin{document}

\date{}

\title{Faster Inference and Training of Large Language Models using Strassen-like Matrix Multiplication Algorithms}

\author{
{\rm Abhinav Jangda}\\
Microsoft Research
} 

\maketitle

\begin{abstract}
Matrix multiplication (matmul) is the building block of large language models (LLMs).
State-of-the-art matmul libraries implementing the cubic matmul algorithm achieve close to peak throughput of hardware.
As matmul is the main bottleneck of training and inference of LLMs, to achieve more performance improvement we need efficient implementations of sub-cubic algorithms that are algorithmically faster than the cubic algorithm.
Although state-of-the-art sub-cubic matmul libraries provide faster matmuls than the cubic matmul libraries, a direct integration of sub-cubic libraries in LLMs leaves significant performance on the table.
Therefore, we present \sysname{}, the first system for training and inference of LLMs using sub-cubic matmul algorithms.

\sysname{} includes the following techniques to improve the runtime performance and accuracy of sub-cubic matmul-based LLMs.
First, it provides quantization techniques to reduce the error of a sub-cubic matmul over the cubic matmul for smaller quantization types.
Second, it provides new techniques to fuse sub-cubic matmul with later non-linear activations and quantization operations.
Third, it optimizes the overlap of sub-cubic matmul with communication operations.
Finally, it caches the summation of weights and manages them with the KV cache.  
We evaluated \sysname{}'s runtime performance and accuracy in training and inference on three LLMs.
It reduces the training time by up to 12\% over PyTorch FSDP and P90 latency for prefill by up to 28\% and decode by up to 10\% over vLLM on H200 GPUs, with negligible reduction in benchmark accuracy.
\end{abstract}


\section{Introduction}
\emph{Large Language Models} (LLMs) have seen rapid adoption in recent years and their usage is expected to increase given their remarkable results in various domains.
To serve this high demand, the infrastructure for serving LLMs has also increased rapidly.
This infrastructure contains millions of Graphics Processing Units (GPUs) because the high parallelism provided by GPUs is suited for LLMs' underlying operations.

An LLM takes an input token sequence and generates the next token by multiplying the input with a sequence of layers.
Each layer takes an input activation and multiplies it with its weights to generate an output activation using GPU kernels.
A \emph{matrix multiplication} (matmul) operation multiplies input, $X \in \mathbb{R}^{M\times K}$, with weights, $W \in \mathbb{R}^{K\times N}$, and produces output $Y \in \mathbb{R}^{M\times N}$, such that $Y = X \times W$.
The classic algorithm to compute matmul is the three nested loop algorithm that does $M \times N \times K$ multiplications and has $O(N^3)$ complexity.
Therefore, we call this algorithm the \emph{cubic} algorithm.
State-of-the-art GPU-based matmul libraries, such as NVIDIA cuBLAS~\cite{cublas} and CUTLASS~\cite{cutlass}, efficiently implement this cubic algorithm.
These implementations achieve peak performance at matmul sizes that occur in both LLM training and inference.
Hence, to achieve even faster and cost-efficient LLMs beyond the theoretical throughput, we need efficient implementations of \emph{sub-cubic} matmul algorithms.

Strassen-like matmul algorithms are a class of sub-cubic recursive algorithms, where each recursion level divides $Y$, $X$, and $W$ into 2$\times$2 quarter-matrices and reduces multiplications from $2^3$ to 7.
By recursively applying this scheme, these algorithms do $O(N^{log_2 7}) = O(N^{2.81})$ multiplications.
However, a recursion level also does extra sums on inputs and on outputs, which vary with the kind of algorithm.
For example, the Strassen algorithm~\cite{Strassen1969} does 12$\frac{\N^2}{4}$ input-sums and 10$\frac{\N^2}{4}$ output-sums, and the Strassen-Winograd algorithm~\cite{winograd1971} does 8$\frac{\N^2}{4}$ input-sums and 7$\frac{\N^2}{4}$ output-sums.

State-of-the-art sub-cubic matmul CUDA implementations~\cite{subcuber-pldi26} outperform cubic matmul libraries on a wide range of matmul sizes but realizing these kernel-level gains in LLM training and inference requires addressing three key challenges.
First, existing works show that sub-cubic matmuls have rounding errors compared to the cubic matmul in 32-bit and 64-bit precision floats due to the extra additions and these errors get amplified for smaller types, like 16-bit floats~\cite{subcuber-pldi26}.
With even smaller types like 8-bit and 4-bit floats becoming common for LLMs, sub-cubic matmul implementations should reduce the rounding error while ensuring high performance using GPUs' low-precision tensor-core units.
Second, state-of-the-art LLM engines \cite{tensorrt-llm,flashinfer,cheng2026mpk,megamoe,deepgemm,deepep} apply several advanced optimizations of cubic matmul with other operations in LLMs, such as fusing later non-linear functions with matmul, and overlapping distributed GPU communication with matmul.
However, a straightforward application of these advanced optimizations to sub-cubic matmul kernels would lead to inefficient kernels because of the inherent difference in cubic and sub-cubic algorithms.
Moreover, sub-cubic algorithms provide us with optimization opportunities that are not available in the cubic algorithm.
Therefore, applying these optimizations requires re-thinking them for the sub-cubic algorithm.
Third, since sub-cubic kernels do input-sums on the input activation and weight matrices, they can have slowdowns over the cubic matmul for small sizes.
Fortunately, the input-sums of weight matrices can be avoided when weights are static during LLM inference and several post-training scenarios.
Therefore, LLM engines should use this redundancy to avoid performance reduction for small sizes.

\begin{figure}[t]
  \centering
    \includegraphics[width=0.85\linewidth]{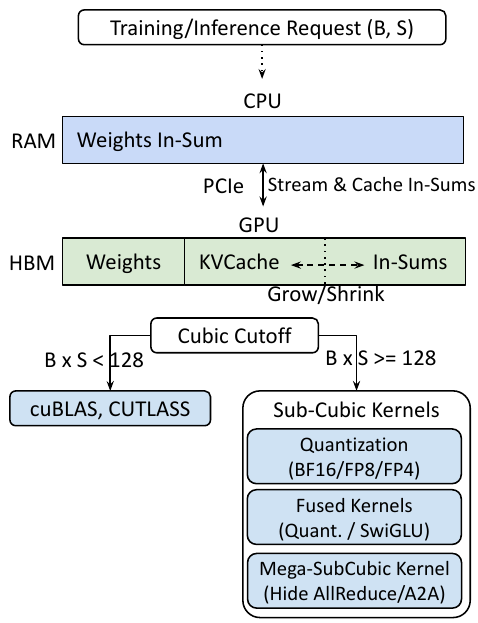}\par
    \caption{\sysname{} takes a training or inference request and runs that efficiently using sub-cubic kernels while managing the GPU memory.
    }
    \label{fig:system}
\end{figure}

In this paper, we present \sysname{}, the first system to use sub-cubic matmuls for efficient training and inference serving of LLMs.
Figure~\ref{fig:system} shows the architecture of \sysname{}'s engines that address the above challenges.
First, its sub-cubic input- and output-sum implementations follow the quantization process of quantized types and use high-precision float types for computation (Section~\ref{sec:quantization}).
For example, weights in a block-scaled 8-bit floating point type (\texttt{fp8}) contain 32-bit float scaling factors for each 1-D or 2-D block of fixed size.
Our kernels compute input-sums by de-quantizing the input by multiplying with scaling factors and then compute input-sums with scaling factors in 32-bit floats. 
Second, it contains novel techniques to fuse sub-cubic matmul kernels with complex non-linear activation functions like SwiGLU~\cite{shazeer2020gluvariantsimprovetransformer}, quantization of inputs, quantization of outputs, and overlapping of sub-cubic matmul kernels with distributed GPU communication operations (Section~\ref{sec:fusion} and \ref{sec:overlapping}).
Moreover, these kernels can also fuse a sequence of input-quantization, sub-cubic matmul, and output-quantization.
We represent these complex fusions as row and column permutation functions on inputs and outputs.
An unintended result is that many of these fusion techniques, although designed for sub-cubic matmul kernels, are also applicable to cubic matmul kernels, whereas existing inference engines apply these fusions in limited cases.
Third, it pre-computes input-sums of weights in CPU RAM and caches these input-sums in GPU memory as reclaimable storage (Section~\ref{sec:system-design}).
Since the KV cache on the GPU increases after decoding every token, our system manages these input-sum weights without any reduction in maximum batch size and KV cache on GPU.
This pre-computation reduces extra sums done by sub-cubic algorithms leading to increased performance of sub-cubic matmul kernels.
Nevertheless, cubic kernels are faster than sub-cubic for small batch sizes, thus, our system contains a cut-off to call cubic kernels.
Finally, it compiles all these decisions within the sub-cubic kernels to avoid the CPU control plane, which reduces any stall from the CPU side.

\sysname{}'s sub-cubic kernels are based on SubCuber~\cite{subcuber-pldi26}, the inference engine extends vLLM~\cite{vllm}, and the training engine extends PyTorch FSDP~\cite{fsdp}.
We evaluate our system on three LLMs with diverse quantizations: Qwen 2.5 72B BF16~\cite{qwen-2.5}, Qwen 3.5 27B FP8~\cite{qwen-3.5}, and Muse Spark 816B NVFP4~\cite{muse-spark-816B}.
The evaluation on NVIDIA H200 GPUs of various inference and LoRA~\cite{lora} based fine-tuning shows significant improvement over state-of-the-art baselines (Section~\ref{sec:evaluation}) with similar accuracy to cubic matmuls.
Runtime performance evaluation on widely used prefill and decode traces shows a 10--28\% reduction in P90 time-to-first-token (TTFT) and a 5--10\% reduction in time-between-tokens (TBT) over vLLM.
Furthermore, the per step LoRA fine-tuning time on several datasets reduces by up to 12\% over PyTorch FSDP.
Hence, \sysname{} provides significant runtime improvements in inference and training using sub-cubic matmul algorithms with negligible reduction in quality of models.

\section{Background}
\subsection{Large Language Model Architecture}
A large language model (LLM) contains several Transformer blocks~\cite{attention-is-all-you-need}, where each block is made  of full attention (FA) or delta attention (DA) and a multi-layer perceptron (MLP) or a mixture of experts (MoE).
Each of these is made of several layers, which do matmul of \emph{input activation} (X) and \emph{weights} (W) to give \emph{output activation} (Y).
Both attention types have a layer to project input activation to Queries (Q), Keys (K) and Values (V), and a layer to project to output activation.
An MLP contains two matmuls and a non-linear activation function like SwiGLU between them.
An MoE contains several MLP experts that tend to only some of the tokens.

An LLM inference call processes $B\times S$ tokens, where $B$ denotes requests per batch and $S$ denotes tokens per request.
Inference has two phases: \emph{prefill} that processes all input tokens, i.e. $S\geq 1$, and \emph{decode} that generates one token at a call, i.e. $S=1$.
An LLM contains a KV cache per layer that caches all the previously processed and generated tokens.
LLM training includes a forward pass (similar to inference) and a backward pass, which calculates gradients of all weights and updates weights using gradient descent.
After training, LLMs are post-trained on special datasets using Low Rank Adaptation (LoRA)~\cite{lora}, which updates only extra low-rank weights but not LLM weights.

LLMs can be divided across multiple GPUs using distribution strategies, which call a collective communication across GPUs: \emph{data parallelism} (DP) divides data and adds an AllGather and AllReduce, \emph{tensor parallelism} (TP) divides weights and adds an AllReduce, \emph{pipeline parallelism} (PP) distributes layers and adds P2P Sends-Recvs, and \emph{expert parallelism} (EP) distributes experts and adds AllToAll before and after MoE.
Moreover, PyTorch's Fully Sharded Data Parallelism (FSDP)~\cite{fsdp} is a distributed strategy for training and divides data and weights across GPUs to run an AllGather before every matmul to gather weights.
Table~\ref{tab:gemm-shapes-strassen-levels} shows all matmul calls in three recent LLMs of various sizes for TP.

\subsection{Strassen-like MatMuls on NVIDIA GPUs}
\begin{figure}[t]
  \centering
  \small
  \setlength{\belowdisplayskip}{3pt}
  \setlength{\belowdisplayshortskip}{3pt}
  \captionsetup{skip=4pt}
  \captionsetup[subfigure]{skip=2pt}
  \begin{subfigure}[t]{\linewidth}
    \begin{equation*}
      \left[
        \begin{array}{cc}
          Y_0 & Y_1 \\
          Y_2 & Y_3 
        \end{array}
      \right]
      =
      \left[
        \begin{array}{cc}
          X_0 & X_1 \\
          X_2 & X_3 
        \end{array}
      \right]
      \times
      \left[
        \begin{array}{cc}
          W_0 & W_1 \\
          W_2 & W_3 
        \end{array}
      \right]
    \end{equation*}
    \caption{Divide all matrices into 4 equal sub-matrices.\label{fig:strassen-winograd:matrix-parts}}
  \end{subfigure}\\[1ex]
  \begin{subfigure}[t]{\linewidth}
    \begin{gather*}
      I^{X}_{0} = X_2 + X_3,\; I^{X}_{1} = I^{X}_{0} - X_0,\; I^{X}_{2} = X_0 - X_2,\; I^{X}_{3} = X_1 - I^{X}_{1} \\
      I^{W}_{0} = W_1 - W_0,\; I^{W}_{1} = W_3 - W_1,\; I^{W}_{2} = I^{W}_{1} + W_0,\; I^{W}_{3} = I^{W}_{2} - W_2
    \end{gather*}
    \caption{8 Input-Sums\label{fig:strassen-winograd:input-sums}}
  \end{subfigure}\\[1ex]
  \begin{subfigure}[t]{\linewidth}
    \begin{gather*}
      M_0 = X_0 \times W_0,\; M_1 = X_1 \times W_2,\; M_2 = I^{X}_{1} \times I^{W}_{2},\; M_3 = I^{X}_{2} \times I^{W}_{1} \\
      M_4 = I^{X}_{0} \times I^{W}_{0},\; M_5 = I^{X}_{3} \times W_3,\; M_6 = X_3 \times I^{W}_{3}
    \end{gather*}
    \caption{7 Sub-Matmuls\label{fig:strassen-winograd:sub-matmuls}}
  \end{subfigure}\\[1ex]
  \begin{subfigure}[t]{\linewidth}
    \begin{gather*}
      O_0 = M_0 + M_2,\; O_1 = O_0 + M_3,\; O_2 = O_0 + M_4
    \end{gather*}
    \caption{3 intermediate Output-Sums\label{fig:strassen-winograd:intermediate-output-sums}}
  \end{subfigure}\\[1ex]
  \begin{subfigure}[t]{\linewidth}
    \begin{gather*}
      Y_0 = M_0 + M_1,\; Y_1 = O_2 + M_5,\; Y_2 = O_1 - M_6,\; Y_3 = O_1 + M_4
    \end{gather*}
    \caption{4 final Output-Sums done by $M_1$, $M_4$, $M_5$, and $M_6$ kernels.\label{fig:strassen-winograd:output-sums}}
  \end{subfigure}
  \caption{Workflow of each recursion level of the Strassen-Winograd algorithm for matmul $Y = X \times W$.
  \label{fig:strassen-winograd}
  \vspace{-1em}
  }
\end{figure}
The Strassen-Winograd (S-W) Algorithm is a recursive algorithm, where each recursion step is shown in Figure~\ref{fig:strassen-winograd}. It is a variation of the Strassen algorithm that reduces the number of extra additions.
Each step does a total of 8 \emph{input-sums} on both inputs ($I^X_0$ to $I^X_3$ and $I^W_0$ to $I^W_3$), 7 smaller sub-matmuls ($M_0$ to $M_6$), and 7 \emph{output-sums} on outputs of sub-matmuls ($O_0$ to $O_2$ and $Y_0$ to $Y_3$).
SubCuber~\cite{subcuber-pldi26} implements efficient GPU kernels for Strassen-like algorithms.
SubCuber runs the S-W matmul algorithm as follows: a $\kernel{1}$ kernel for $M_0$, which reduces the overhead of computing input-sums by interleaving input-sum loads/stores with the $M_0$ sub-matmul, and six $\kernel{4}$ kernels for $M_1$ to $M_6$, which compute sub-matmuls and output-sums efficiently using kernel fusion.

These kernels divide a matmul into 2-D blocks, known as tiles, of size $T_M\times T_N$.
Each tile is computed in parallel and assigned to one Streaming Multiprocessor of the GPU.
Computing a tile is done in two phases: matrix-multiply accumulate (MMA) that loads inputs and multiplies them in thread-local registers and epilogue (EPI) that writes the computed tile from registers to memory.
The EPI phase divides the tile into epilogue tiles of size $ET_M\times ET_N$ and runs $\frac{T_M}{ET_M} \times \frac{T_N}{ET_N}$ iterations, where each iteration loads elements from registers to shared memory, executes a fused function on these elements, and finally, writes them to memory.

\begin{table}[t]
  \centering
  \renewcommand{\arraystretch}{1.15}
  \setlength{\tabcolsep}{3pt}
  \begin{tabular*}{\columnwidth}{@{\extracolsep{\fill}}lccc@{}}
    \toprule
    Model \& Quantization & MatMul & $K \times N$ & Level \\
    \midrule
    \multirow{4}{*}{\shortstack[l]{Qwen 2.5 72B \\ W16A16}}
      & FA QKV & $8192 \times \frac{10240}{\mathrm{TP}}$ & 1 \\
      & Attn. out & $\frac{8192}{\mathrm{TP}} \times 8192$ & 1 \\
      & MLP 1 & $8192 \times \frac{59136}{\mathrm{TP}}$ & 1 \\
      & MLP 2 & $\frac{29568}{\mathrm{TP}} \times 8192$ & 2 \\
    \midrule
    \multirow{5}{*}{\shortstack[l]{Qwen 3.5 27B \\ W8A8}}
      & DA QKV & $5120 \times \frac{14336}{\mathrm{TP}}$ & 1 \\
      & FA QKV & $5120 \times \frac{10240}{\mathrm{TP}}$ & 1 \\
      & Attn. out & $\frac{6144}{\mathrm{TP}} \times 5120$ & 1 \\
      & MLP 1 & $5120 \times \frac{34816}{\mathrm{TP}}$ & 1 \\
      & MLP 2 & $\frac{17408}{\mathrm{TP}} \times 5120$ & 1 \\
    \midrule
    \multirow{6}{*}{\shortstack[l]{Muse Spark 816B \\ W4A16}}
      & FA QKV & $8192 \times 10240$ & 1 \\
      & Attn. out & $8192 \times 8192$ & 1 \\
      & Pre-expert & $8192 \times 4096$ & 1 \\
      & MoE 1 & $4096 \times 8192$ & 1 \\
      & MoE 2 & $4096 \times 4096$ & 1 \\
      & Post-expert & $4096 \times 8192$ & 1 \\
    \bottomrule
  \end{tabular*}
  \caption{All matmul shapes and their S-W recursion levels in LLMs used in this paper.
  The $M$ dimension (not shown) for a matmul is the number of tokens.
  \textit{WXAY} represents X-bits for weights and Y-bits for activations.
  \textit{FA}, \textit{DA}, and \textit{TP} refer to full attention, delta attention, and tensor parallelism GPUs.}
  \label{tab:gemm-shapes-strassen-levels}
\end{table}

\section{Sub-Cubic Matmul on Quantized Types}
\label{sec:quantization}
An LLM's weights and activations are quantized to lower precision floats, such as 16-bit brain-float (\texttt{bf16}), 8-Bit float (\texttt{fp8}) and 4-bit float (\texttt{fp4}), to reduce memory usage.
However, the rounding error of input-sums and output-sums in the S-W algorithm amplifies with reduced precision.
For example, MLP1 matmul for Qwen 2.5 (Table~\ref{tab:gemm-shapes-strassen-levels}) on elements in [-1,1] has these maximum absolute errors for various types:   \texttt{fp32} is $10^{-3}$, \texttt{bf16} is $10^{-1}$, \texttt{fp8} is $10^{1}$ and \texttt{fp4} is $10^{1}$.
One way to solve this problem is to store input- and output-sums in high precision floats but high precision floats cannot utilize the high throughput of tensor cores.
Thus, input- and output-sum computation needs to reduce error while ensuring sums are stored in low precision.
This section discusses quantization techniques and their adaptation to input- and output-sums.

Brain-Float 16-bit (\texttt{bf16}) is the most widely used quantization format because
it provides the same range as \texttt{fp32} but has lower precision.
Thus, LLMs are trained using \texttt{bf16}  and for efficient inference they are quantized to lower precision.
Scaled Floats store each element in low precision with a scaling value for a block of elements.
The scaling value is the maximum element of that block divided by the maximum range of the data type.
For example, 8-bit block-scaled floats (\texttt{fp8}) and NVIDIA's 4-bit micro-scaled float (\texttt{nvfp4}) store each element in \texttt{fp8} or \texttt{fp4} with \texttt{fp32} or power-of-two scaling factors for every block of elements.
The size of each block varies with the model, e.g., Qwen 3.5 has a block size of 128$\times$128 for weights and 128 elements of activation, while Muse Spark has a block size of 16$\times$16 for \texttt{nvfp4} weights.

However, a model 
can quantize weights to lower precision to reduce their memory space but keep activations in higher precision.
Table~\ref{tab:gemm-shapes-strassen-levels} shows bit-widths of weights and activations as \textit{WXAY}, where X and Y are bit-widths of weight and activation respectively.
When activations are in lower precision, like \texttt{fp8} in Qwen 3.5, each matmul always outputs \texttt{bf16} activations for non-linear activation functions and quantizes the \texttt{bf16} input to lower precision before every matmul.

\subsection{Quantizing Input- and Output-Sums}
We describe our process to quantize input- and output-sums.

\spara{Input-Sums Quantization}
\sysname{} kernels compute quantized input-sums and their scaling factors.
First, they cast all input elements to FP32 and multiply elements with their scaling factors (if applicable).
Then, they compute input-sums in FP32 and determine the scaling factors for each block.
The scaling factor for a block is $\frac{\max_{ij} |b_{ij|}}{FP_{max}}$, where $b_{ij}$ is an element of the block $b$ and $FP_{max}$ is the maximum value of the floating-point datatype.
Finally, each element is scaled down by this factor to ensure it is within the datatype's range and cast to a smaller datatype.

While the above process reduces error over a naive method, computing input-sums from low precision inputs would still lead to lost information.
Therefore, \sysname{} creates quantized checkpoints including input-sums from the base weights in higher precision.
Similarly, quantized input-sums for input activation are generated from higher precision.

\spara{Output-Sums Quantization}
Since all models outputs \texttt{bf16}, \sysname{} stores both intermediate output-sums and final outputs in \texttt{bf16}.
It casts intermediate output-sums to \texttt{fp32} for summation before converting the result back to \texttt{bf16} for storage.
All sub-cubic kernels also use \texttt{fp32} accumulation for tensor-core matrix multiplications.

\spara{Reduction in Error}
This process shows a significant reduction in error over the naive conversion.
For example, on MLP1 of Qwen 2.5 with elements from [-1,1], the maximum absolute error reduces to $10^{-2}$ for \texttt{bf16}, \texttt{fp8}, \texttt{fp4}.
Sections~\ref{sec:eval:inference-accuracy} and ~\ref{sec:eval:train} show negligible accuracy loss on several datasets.

\section{Advanced Fusion with Sub-Cubic Kernels}
\label{sec:fusion}
Fusing matmul with dependent pointwise operations is a common optimization technique for cubic matmul kernels~\cite{10.1145/3620666.3651369,tensorrt-llm,flashinfer,pytorch-compiler}.
In an LLM, there are several opportunities for this fusion: non-linearity between MLP layers and quantization of input or output activations to matmul.
This section presents fusion techniques for the S-W algorithm and these operations.
Furthermore, our fusion techniques generalize across sub-cubic and cubic matmuls, while current systems can fuse only some of these operations in limited cases with cubic matmul kernels.
For example, TensorRT-LLM~\cite{tensorrt-llm}, FlashInfer~\cite{flashinfer}, and MPK~\cite{cheng2026mpk} fuse matmul with non-linearity in MoE but not in MLP and do not fuse post-quantization for block-scaled types on Hopper GPUs.
Moreover, none of these reduces the latency of quantization kernels for the input to a matmul.
The key to the generalization of these optimizations to all matmul algorithms is the following theorem.

\begin{definition}
A \emph{permutation function} $P : \mathbb{R}^{M\times N} \rightarrow \mathbb{R}^{M\times N}$ is a bijective function that takes an input matrix $X \in \mathbb{R}^{M\times N}$ and returns a new matrix that is a permutation of the rows or columns or both of the input matrix.
A \emph{row permutation function} $P^r$ only permutes rows of the matrix.
A \emph{column permutation function} $P^c$ only permutes columns of the matrix.
\end{definition}

\begin{theorem}
\label{theorem:1}
Let $P^r$ and $P^c$ be row and column permutation functions, $X \in \mathbb{R}^{M\times K}$, $W \in \mathbb{R}^{K\times N}$ be inputs to a matmul, and $Y=X \times W$ be the output of the matmul.
Then there exists a permutation function $P^{rc}$ for $Y$ such that
\[
P^{rc}\!\left(P^r\left(X\right)\left(P^c\left(W\right)\right)\right) = Y
~ \text{, where}\]
\[
P^{rc}(Y) = {(P^{r})}^{-1}\left({(P^{c})}^{-1}\left(Y\right)\right)
\]
\end{theorem}

\begin{proof}
Each entry of $XW$ is the dot product of a row of $X$ with a column of $W$.
Permuting the rows of $X$ and the columns of $W$ does not change these dot products, only their positions in the output.
Therefore, $P^{rc}$ first undoes $P^c$ and then $P^r$.
\end{proof}

\begin{corollary}
  \label{corollary:2}
Under the assumptions of Theorem~\ref{theorem:1}, given input matrices and permutation functions, the output permutation $P^{rc}$ is the same for all matmul algorithms.
\end{corollary}

\sysname{} fuses matmul kernels with dependent non-linearity and quantization kernels by creating permutations for input activations, weights, and output based on tile sizes and epilogue tile sizes. 
We use the S-W algorithm as an example but Corollary~\ref{corollary:2} shows these permutations are applicable to all matmul algorithms.

\subsection{Prologue and Epilogue Fusion}
\label{sec:fusion:prologue-epilogue}
Sub-cubic kernels provide two fusion opportunities: prologue operations with input-sum kernels or epilogue operations with final output-sum kernels.

\spara{Prologue Fusion in Input-Sum Kernels}
Operations on inputs to a matmul can be fused with input-sum computations to utilize the latency hiding capability of the $\kernel{1}$ kernel for $M_0$.
Thus, a threadblock tile at $(m,n)$ of the $\kernel{1}$ kernel computes $M_0$ and loads all inputs at tile $(m,n)$, applies the prologue operation on the input, computes input-sums, and writes new input with input-sums for other $M_i$s at the tile index.
This fusion does require running the operation on the input of $M_0$ in a separate kernel but since the input of $M_0$ is a quarter-matrix, the cost of separate kernel is reduced by 4 times.

\spara{Epilogue Fusion in Final Output-Sum Kernels}
Operations on a matmul's output are fused with final output-sum kernels to avoid reading and writing intermediates.
The final output-sum kernel, i.e. the $\kernel{4}$ kernel, first computes tiles of the output, then applies the operation on the tile, and finally, writes the tile to memory.
In contrast, the intermediate output-sum kernels do not apply any epilogue operation.
These fusions are implemented using CUTLASS's EVT framework~\cite{10.1145/3620666.3651369}.

\begin{figure}[t]
  \centering
    \includegraphics[width=0.85\linewidth]{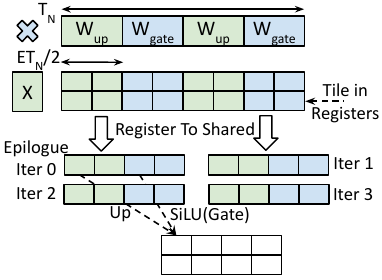}\par
    \caption{
The workflow of fused sub-cubic matmul and SwiGLU non-linearity with two weights $W_{up}$ and $W_{gate}$.
Both weights are concatenated with their corresponding $\frac{ET_N}{2}$ columns permuted.
This ensures each epilogue iteration has both up and gate values to compute SwiGLU.
    }
    \label{fig:swiglu-fusion}
\end{figure}

\subsection{Fuse Gated Linear Units}
Gated Linear Unit (GLU) activations take two input activation matrices, $Y_{up}, Y_{gate} \in \mathbb{R}^{M \times N}$ and outputs $Y_{up} \odot Fn(Y_{gate})$, where $Fn$ is an activation function and $\odot$ is elementwise multiplication.
For example, SwiGLU sets $Fn(Y_{gate}) = \frac{Y_{gate}}{1 + e^{-Y_{gate}}}$ and GeGLU sets $Fn(Y_{gate}) = \frac{Y_{gate}}{2}\left(1 + \operatorname{erf}\left(\frac{Y_{gate}}{\sqrt{2}}\right)\right)$~\cite{shazeer2020gluvariantsimprovetransformer}.
Recent LLMs use SwiGLU within MLP or MoE blocks, such that, $Y_{up} = X \times W_{up}$ and $Y_{gate} = X \times W_{gate}$, i.e., both $Y$s are products of input with $W_{up}$ and $W_{gate}$ weights.

Figure~\ref{fig:swiglu-fusion} shows the fusion of sub-cubic matmul and SwiGLU using epilogue fusion and column permutation.
It concatenates columns of both weight matrices to $W_{ug}$ and permutes columns of $W_{ug}$ by $\frac{ET_N}{2}$, such that the first $\frac{ET_N}{2}$ columns are of $W_u$, the second $\frac{ET_N}{2}$ columns are of $W_{g}$, and so on.
Thus, $P^c(c)$ maps the column index, $c$, to permuted column as:
\[
\begin{aligned}
P^c(c) ={}& ET_N\left\lfloor\frac{c \bmod N}{\frac{ET_N}{2}}\right\rfloor + \frac{ET_N}{2}\left\lfloor\frac{c}{N}\right\rfloor + (c \bmod \frac{ET_N}{2}).
\end{aligned}
\]
Therefore, columns of the $Y_{ug}$ also follow the same permutation.
The epilogue tiling in each final output-sum kernel loops over all computed elements stored in registers.
Each epilogue tile iteration loads $ET_M \times ET_N$ sub-tile of the computed tile elements in shared memory.
The permutation ensures that each iteration contains $\frac{ET_N}{2}$ columns of $Y_{up}$ and $Y_{gate}$ in the shared memory.
The fusion operation computes GLU using up and gate elements.
Since only $\frac{ET_N}{2}$ columns remain after this pairwise multiplication, each iteration stores $ET_M \times \frac{ET_N}{2}$ elements to the global memory.
Hence, the GLU epilogue fusion avoids extra reads and writes of intermediate activations.

While this optimization depends on epilogue tile sizes, we found in our profiling that $ET_N$ does not change on the best-performing kernels for each input size.
Thus, \sysname{} applies this weight transformation during initialization.


\subsection{Fuse Quantization}
\label{sec:fusion:quantization}
\begin{figure*}[t]
  \centering
  \begin{subfigure}[t]{0.26\textwidth}
    \centering
    \includegraphics[width=0.6\linewidth]{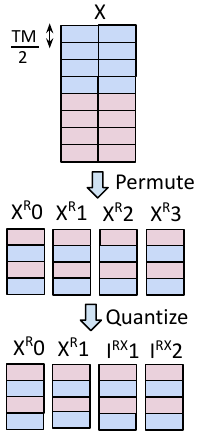}\par
    \caption{Permute rows of $X$ in $\frac{T_M}{2}$ blocks.}
    \label{fig:input-sum-quantization-fusion:reorder}
  \end{subfigure}
  \hfill
  \begin{subfigure}[t]{0.72\textwidth}
    \centering
    \includegraphics[width=\linewidth]{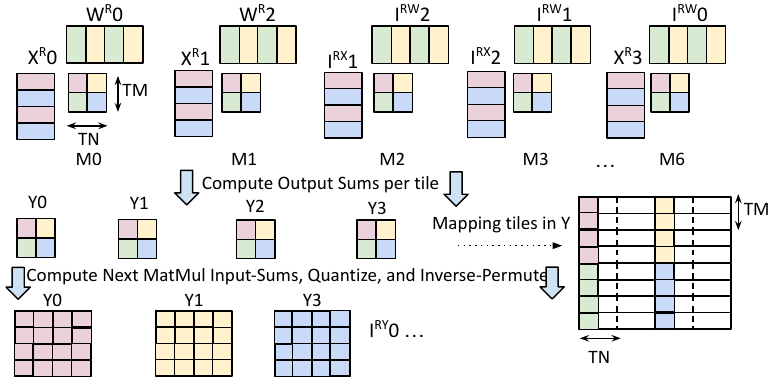}\par
    \caption{The S-W kernels multiply permuted input-sums of $X$ and $W$ to give non-permuted quantized $Y$.}
    \label{fig:input-sum-quantization-fusion:epilogue}
  \end{subfigure}
  \caption{The workflow of fusing quantization of input-sums of $Y$ with the S-W matmul $Y = X \times W$.
  }
  \label{fig:input-sum-quantization-fusion}
\end{figure*}
Since quantization of a matmul's input is obtained using a separate kernel, fusing this kernel with the matmul would reduce the quantization overhead significantly.
Given an LLM layer as a series of matmul operations, the quantization of inputs of a matmul can be fused to the sub-cubic matmul kernel as a prologue for this matmul or as an epilogue to the previous matmul.
For example, MLP1's output is the input to MLP2, the fusion of MLP1 output's quantization can be achieved as epilogue fusion and the MLP1's input quantization can be fused as the prologue in MLP1's sub-cubic matmul kernel.
While existing systems can utilize the epilogue fusion for cubic matmul kernels, the prologue fusion can be exploited only due to the structure of the sub-cubic algorithm.
We now explain both fusion implementations.

\spara{Prologue Input Quantization Fusion}
Fusing quantization of input into the prologue of the input-sum kernel hides the latency of loads and stores behind the first sub-matmul, which is $M_0$ in the S-W algorithm.
We extend the prologue fusion of Section~\ref{sec:fusion:prologue-epilogue} to handle computing scaling factors.
After a threadblock of the input-sum kernel, the $\kernel{1}$ kernel, has loaded a tile of all quarter-matrices of the input from global to shared memory, it computes scaling factors as follows.
First, threads load their corresponding elements from shared memory to registers and cast these elements to \texttt{fp32}.
Then, threads compute input-sums in \texttt{fp32} and find out the scaling factors for each quantized-block.
Since finding scaling factors for each block involves a max reduction across threads, threads use parallel tree-reduction to find the maximum efficiently.
This tree-reduction is achieved by finding the maximum using shuffle sync instructions\footnote{\_\_shfl\_*\_sync enables threads in a warp to read each other's registers} within each warp and through shared memory across warps.
Finally, all elements of input-sums are quantized using the scaling factors and computed elements are written to the global memory.

\spara{Epilogue Output Quantization Fusion}
While the prologue fusion is widely applicable to individual matmul operations, it still requires quantization for a quarter-matrix of the input.
Fortunately, for back-to-back matmul cases, like in MLP and MoE, this quantization for the consumer matmul can be fused in the epilogue of the producer matmul.
However, fusing quantization in the epilogue should also compute quantized input-sums for the next matmul.
Figure~\ref{fig:input-sum-quantization-fusion} shows the workflow of this epilogue fusion of quantization in final output-sum kernels in two steps.

First, the source sub-cubic matmul permutes rows of input activation by interleaving $\frac{TM}{2}$ rows of top/bottom halves of the activation and permutes columns of weights by interleaving $\frac{TN}{2}$ columns of left/right halves of weights (Figure~\ref{fig:input-sum-quantization-fusion:reorder}).
This permutation ensures each computed tile of output contains corresponding elements of all quarter-matrices of the output.
Thus, the row permutation function $P^r(r)$ maps an original row index $r$ to its permuted position as follows:
\[
\begin{aligned}
P^r(r) ={}& TM\left\lfloor\frac{r \bmod (M/2)}{TM/2}\right\rfloor + \frac{TM}{2}\left\lfloor\frac{2r}{M}\right\rfloor + \left(r \bmod \frac{TM}{2}\right)
\end{aligned}
\]
Similarly, define the column permutation $P^c(c)$ for weights.

Second, the sub-cubic matmul kernels compute quantization of all 4 input-sums of the output for the next matmul because each computed final output tile contains corresponding elements of quarter-matrices of the output (Figure~\ref{fig:input-sum-quantization-fusion:epilogue}).
Then, final output-sum kernels use the following inverse permutation, $P^{rc}(r,c)$, and store all input-sums for the next matmul.
\[
\resizebox{\columnwidth}{!}{%
$\displaystyle
\begin{aligned}
P^{rc}(r,c) &= (r_{\mathrm{orig}}, c_{\mathrm{orig}}), \\
r_{\mathrm{orig}} &= \frac{TM}{2}\left\lfloor\frac{r}{TM}\right\rfloor + \left(r \bmod \frac{TM}{2}\right) + \frac{M}{2}\left(\left\lfloor\frac{2r}{TM}\right\rfloor \bmod 2\right), \\
c_{\mathrm{orig}} &= \frac{TN}{2}\left\lfloor\frac{c}{TN}\right\rfloor + \left(c \bmod \frac{TN}{2}\right) + \frac{N}{2}\left(\left\lfloor\frac{2c}{TN}\right\rfloor \bmod 2\right).
\end{aligned}
$%
}
\]
Moreover, this can be combined with the GLU fusion for the first matmul of an MLP/MoE by composing the two column permutation functions because $ET_N \leq T_N$.



\section{Overlapping Dependent Communication}
\label{sec:overlapping}
\begin{figure*}[t]
  \centering
  \begin{subfigure}[t]{0.49\textwidth}
    \centering
    \includegraphics[width=\linewidth]{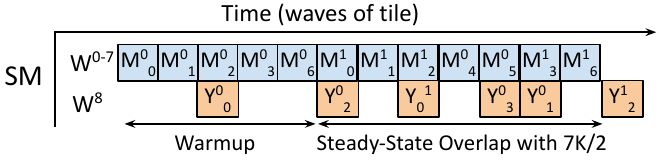}\par
    \caption{Overlapping the S-W algorithm matmul with AllReduce is achieved by scheduling tiles of all $M_i$s by shifting $M_4$ and $M_5$ of tile $t-1$ into the computation of tile $t$.}
    \label{fig:overlapping:allreduce-subcuber}
  \end{subfigure}
  \hfill
  \begin{subfigure}[t]{0.49\textwidth}
    \centering
    \includegraphics[width=\linewidth]{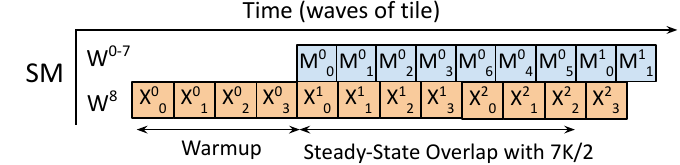}\par
    \caption{Overlapping AllToAll with the S-W algorithm matmul is achieved by receiving a tile of rows of quarter-matrices of input and then running in sub-matmul-inner and tile-outer order.}
    \label{fig:overlapping:all2all-subcuber}
  \end{subfigure}
  \caption{Overlapping tile schedules for the S-W matmul algorithm with AllReduce (left) and AllToAll (right) on a 1-SM GPU where warps 0-7 are for computation and the 8th warp is for communication.
  $M^j_i$ represents computation of the $j^{th}$ tile of $M_i$.
  $Y^j_i$ and $X^j_i$ represent communication of the $j^{th}$ tile of the $i^{th}$ quarter-matrix of output and input respectively.
}
  \label{fig:overlapping}
\end{figure*}
Distributing an LLM across multiple GPUs adds a collective communication operation.
The distribution strategy based on the LLM architecture decides the collective communication operation.
Generally, all distribution strategies fall into two cases: either one of the inputs to matmul is communicated or the output of the matmul is communicated.
However, since these communication operations are bounded by the interconnect bandwidth, they can be significantly slower than matmul.
Therefore, several techniques~\cite{coconet, parallelkittens, tilelink, flux, comet} overlap the communication behind the cubic matmul.
This overlapping hides the communication of the previous tile with the matmul of the next tile.
Thus, increasing the $K$ summation dimension of a matmul increases the amount of overlap, reducing the exposed communication latency.
However, the summation dimension in each sub-matmul is reduced to half, thus, existing overlapping techniques would not be able to hide a significant portion of communication latency.
Fortunately, there are 7 of these sub-matmuls whose tiles can be scheduled in multiple tile waves to maximize the overlap.

\sysname{} controls the scheduling of each tile of sub-matmul kernels to maximize the overlap by creating a \emph{mega sub-cubic kernel}.
A mega sub-cubic kernel combines all seven sub-matmuls into a single kernel and supports various output-sum tile schedules.
Figure~\ref{fig:overlapping} shows the tile schedule that maximizes overlapping for two scenarios: (i) tensor parallelism that does AllReduce on output of matmul, and (ii) expert parallelism that adds an AllToAll on input of matmul.
These techniques generally also apply to other cases in our evaluation.
In the first scenario (Figure~\ref{fig:overlapping:allreduce-subcuber}), communication of a tile starts after the final output-sum kernels compute it.
The schedule processes all sub-matmuls for the first tile, then sub-matmuls for the next tile, and so on.
For each tile $t>0$, the schedule shifts $M_4^{t-1}$ and $M_5^{t-1}$ to the next tile $t$'s computation between $M_2^t$ and $M_3^t$.
This interleaving leaves at most one idle wave between successive output transfers in steady state.
For example, from $M_0^1$ through $M_3^1$, the communication warp sends $Y_2^0$, $Y_0^1$, $Y_3^0$, and $Y_1^0$.
Thus, this schedule enables overlapping of $\frac{7K}{2}$ iterations with 4 final-output sum tiles, leading to overlapping with $\frac{7K}{8} = 0.875K$ iterations on average per tile.
While this schedule is specific to the S-W algorithm, \sysname{} can find these schedules using the output-sum dependency graph, enumerating legal interleavings of sub-matmuls from adjacent tiles and selecting the order that minimizes the longest steady-state gap between output tiles.

In the second scenario (Figure~\ref{fig:overlapping:all2all-subcuber}), computation of a tile starts after a tile row of each quarter-matrix of input has arrived.
The mega sub-cubic kernel schedules all sub-matmuls for each tile and then goes to the next tile.
In the next phases, we achieve steady-state overlap where incoming rows of all quarter-matrices get overlapped with tile computation.
Thus, we achieve overlapping with $0.875K$ iterations.

The mega-sub-cubic kernel implements overlapping using a \emph{communication-specialized warp} per tile. 
Since communication between GPUs is achieved through NVIDIA's Tensor Memory Accelerator (TMA)'s bulk read/writes over NVLINK,
TMA only needs a single warp to do communication.
The communication-warp maintains a \emph{communication-queue} that stores tiles whose communication is pending.
When a tile is computed by computation warps, the tile is pushed to the communication-queue.
The communication-warp dequeues the tile and runs the communication algorithm.

\section{Sub-Cubic Training and Inference System}
\label{sec:system-design}
This section discusses the design of \sysname{} in inference and training systems.

\subsection{Cubic Cut-Off Switch}
A matmul operation is invoked with different numbers of rows, i.e. the number of tokens, which varies the shape of Tensor Core instructions executed from 64x256 to 64x8.
We benchmarked throughput per SM of tensor core shapes on an NVIDIA H200 as: 6.4~TFLOP/s for $64\times256$, $64\times128$, and $64\times64$ instructions, but it falls to 4.2~TFLOP/s at $64\times32$ and 2.6~TFLOP/s at $64\times16$.
Thus, the throughput of Tensor Core instructions reduces by 1.5$\times$ for the sub-cubic algorithm for sizes lower than 64x128, which is higher than the algorithmic savings.
Thus, \sysname{} implements a \emph{cut-off switch} to cubic kernels when rows per matmul are less than 128.
This switch is implemented in the first sub-cubic kernel where the kernel switches to full input sizes and strides with all other sub-matmul kernels becoming a no-op.


\subsection{Streaming Input-Sum of Weights}
Weights of an LLM are static during inference and some training scenarios, like fine-tuning using LoRA~\cite{lora}.
Thus, each inference and forward pass request would re-compute input-sums of weights.
Avoiding these redundant computations would allow performance improvement on sub-cubic kernels especially for lower sizes.
However, storing these input-sums of weights in the GPU would increase GPU memory usage leading to less memory available for storing tokens and KV cache.
The size of input-sums of weights depends on the level and algorithm, e.g., for the S-W algo there are 4 input-sums at level 1 leading to the same size as weights.
\sysname{} stores input-sum weights in the CPU RAM and transfers them into a reclaimable cache buffer on the GPU, while maximizing the reuse and minimizing the transfer overhead.
We now explain these components in detail.


\subsubsection{Transferring Input-Sums of Weights}
\sysname{} stores input-sums of all weights in the CPU RAM.
Current systems like NVIDIA HGX have significantly more RAM than the size of model weights.
Moreover, satisfying the latency requirement of models in inference requires distributing the model on multiple nodes, thus increasing the available RAM capacity.
All input-sums of weights are stored in page-locked memory using \texttt{cudaMallocHost} to ensure full bandwidth transfer using \texttt{cudaMemcpy} to GPU HBM.
Two input-sum weight buffers for $T_G$ layers' weights are also allocated in the GPU memory.
Additionally, the following buffers are allocated in page-locked memory using \texttt{cudaHostAllocMapped} and get a Unified-Virtual Addressing (UVA) pointer using \texttt{cudaHostGetDevicePointer}:
(i) a long integer semaphore for each layer to synchronize CPU and GPU,
(ii) a long integer that has the GPU destination address for weight transfer,
and (iii) a long integer that stores the index of the next layers to transfer weights for.

\sysname{} starts a CPU thread for each GPU and pins that thread to the GPU's NUMA domain.
The CPU thread initiates transfer of input-sums of weights of the layer requested by the GPU to the buffer address (Section~\ref{sec:training-inference:managing-input-sums} discusses how the GPU decides the address of the buffer).
The CPU thread transfers input-sums of $T_G$ layers in bulk, where $T_G$ is the minimum number of layers for which CPU to GPU transfer provides maximum bandwidth.
The value for $T_G$ is obtained by profiling during the initialization and is typically only a few layers that add up to 128 MB of weights.
We now discuss how these transfers are initiated by the GPU.

\subsubsection{Managing Input-Sums of Weights}
\label{sec:training-inference:managing-input-sums}
\sysname{} caches input-sum weights in the GPU memory as a reclaimable buffer and maximizes the performance by overlapping the computation of layers with transfer of input-sums of weights of later layers.
A GPU's memory is reserved for weights, activations and KV cache for inference, and optimizer parameters and weight gradients for training.
Table~\ref{tab:Muse-serving} shows that while storing all input-sums of weights is possible, it can severely reduce the maximum supported batch size for maximum KV lengths.
Therefore, a caching strategy is needed to minimize the memory usage of input-sums while ensuring high overlap of transfers with computation.




\begin{table}[t]
  \centering
  \small
  \renewcommand{\arraystretch}{1.15}
  \begin{tabular*}{\columnwidth}{@{\extracolsep{\fill}}lrrrrrr@{}}
    \toprule
    \multirow{2}{*}{\shortstack{Input-Sum \\ Weights Status\\ on GPU}} & \multicolumn{6}{c}{\textbf{Maximum batch size for KV Cache Length}} \\
    \cmidrule(l){2-7}
        & 32K & 64K & 128K & 256K & 512K & 1M \\
    \midrule
    No & 407 & 203 & 101  & 50   & 25   & 12 \\
    Full  & 338 & 169 & 84   & 42   & 21   & 10 \\
    Cached & 405 & 201 & 99 & 48 & 25 & 12\\
    \bottomrule
  \end{tabular*}
  \caption{Maximum batch size for different KV cache lengths (tokens) with status of input-sum weights for Muse Spark 816B W4A16 on 2 8xH200 nodes.}
  \label{tab:Muse-serving}
\end{table}



We capture the state of GPU memory, $M$, after allocations of weights of the model, optimizer parameters, and activations as $\langle K^T, I^W \rangle$, where $K^T$ is the set of KV caches of all layers with $T$ tokens and $I^W$ is the set of input-sum weights of all layers.
We also consider a memory usage threshold, $\tau$, usually set to 0.9.
Thus, we should always have the sum of sizes of all KV cache and input-sums be less than the available memory:
\[
\sum_l \left(\mathtt{sz}(K_l^T) + \mathtt{sz}(I_l^W)\right) \leq \tau M
\]
The memory state changes with a prefill or decode request that fills up the KV cache. The KV cache can also be migrated to other GPUs or secondary storage after finishing these requests.
\sysname{} tracks this GPU memory state and manages input-sum caching through a state-machine.
Without loss of generality, we consider only one GPU's memory because the memory state is similar for all GPUs.
An inference or training engine is initialized with an empty KV cache and all input-sums, i.e., the initial state is $\sum_l \mathtt{sz}(I_l^W) \leq M$.
The engine has the following states and actions for each state:

\Circled{1} $\langle$Low $K^T$, Full $I^W$ $\rangle$: When the KV cache and input-sums of all layers fit in the GPU memory,
\[
\sum_l \left(\mathtt{sz}(K^T_l) + \mathtt{sz}(I^W_l)\right) < \tau M \land |I^W| = L,
\] 
then the engine runs with sub-cubic kernels using input-sums on the GPU.
This state is common during the prefill and training's forward phase until the KV cache grows significantly.

\Circled{2} $\langle$ High $K^T$, Full $I^W$ $\rangle$: When the KV cache and input-sum weights have reached the GPU memory limit, i.e.,
\[
\sum_l \left( \mathtt{sz}(K^T_l) + \mathtt{sz}(I^W_l)\right) \geq \tau M \land |I^W| = L,
\]
then the engine reclaims storage from input-sum weights to KV cache.
The engine reclaims weights of consecutive $T_G$ layers on-demand as the KV cache grows because input-sums of weights of one layer can hold the whole KV cache of several tokens.
For example, on the Muse Spark model with EP8, input-sum weights of one layer take 1.3 GiB while KV cache of 32K tokens per batch takes only 0.59 GiB.
To overlap weight transfers with layer computation, the engine evicts cached input-sums in groups of $T_G$ consecutive layers in a dyadic order: first the middle group, then the middle group of each half, then of each quarter, and so on.
PagedAttention~\cite{vllm} allows us to re-claim KV cache to pages because it allocates the cache as discontinuous equally sized pages.


\Circled{3} $\langle$ Large $K^T$, Some-or-None $I^W$ $\rangle$: When the KV cache is large and only some of the input-sum weights are present on the GPU, i.e.,
\[
 \sum_l \left( \mathtt{sz}(K^T_l) + \mathtt{sz}(I^W_l) \right) \geq \tau M \land |I^W| < L,
\]
then input-sums are streamed for reclaimed $T_G$ layers into the empty input-sum weight buffer.
These layer indices and the buffer address are shared with the CPU from a matmul GPU kernel.
However, during decode-only phases, computation of smaller values of (B, S) will take less than the time to transfer.
In this case, the engine does not transfer input-sums of weights and switches to the cubic kernel for these layers.
The engine calculates time to transfer based on the CPU-to-GPU bandwidth obtained during initialization and time for computation per layer for (B, S, T) based on the total floating point operations in the layer and the GPU maximum FLOPs.
Although this is an under-estimation of time as kernels never reach maximum throughput, this method enables computing these times in a sub-cubic kernel using a few instructions.

\Circled{4} $\langle$ Free $K^T$, Some-or-None $I^W$ $\rangle$: After a prefill or decode request is complete, the KV cache is transferred to other nodes or to persistent storage, i.e.,
\[
\sum_l \left( \mathtt{sz}(K^T_l) + \mathtt{sz}(I^W_l)\right) < \tau M \land |I^W| < L,
\] then the engine re-caches input-sum weights by overlapping with current execution in the reverse dyadic order.

\subsection{Implementation}
\sysname{}'s kernels are based on SubCuber~\cite{subcuber-pldi26}, the inference engine extends vLLM~\cite{vllm}, and the training engine extends PyTorch FSDP~\cite{fsdp}.
These kernels implemented in CUDA apply all optimization and fusion techniques in Section~\ref{sec:fusion} and Section~\ref{sec:overlapping}.
The inference engine supports both prefill-decode disaggregation~\cite{splitwise, distserve} and continuous batching~\cite{orca,saarthi}.
The training engine supports both pre-training and post-training scenarios with parameter-efficient techniques like LoRA~\cite{lora}.
The cubic cut-off switches, input-sum transfer coordination with the CPU and time estimations are added in sub-cubic matmul kernels.

\spara{AI Tools} Our development used AI tool assistance only to find and fix bugs.
We found that AI tools cannot write complex research CUDA/C++ code but they are quick to fix bugs. 


\section{Evaluation}
\label{sec:evaluation}
This section evaluates \sysname{} in inference and training scenarios against state-of-the-art baselines.

\subsection{Experimental Setup}
We run our experiments on two NVIDIA H200 DGX nodes and each node has two Intel Xeon Platinum 8480C CPUs with 2 TBs of RAM and 8 H200 GPUs.
An H200 GPU has 141 GB of global memory with 4.8 TBps bandwidth and provides 989 TFLOPs for \texttt{bf16} and 1978 TFLOPs for \texttt{fp8}.
The CPU is connected to GPUs using PCIe 5 x16 with 64 GBps unidirectional bandwidth.
We use CUDA 13.2, CUTLASS 4.4, Python 3.13, and vLLM 0.34.0 running on Ubuntu 24.04.
For end-to-end runs, we report the mean runtime of 20 runs after 5 warmup runs and for individual kernels, we report the mean runtime of 1000 runs after 100 warmup runs.
These repeated runs ensure that the standard deviation is within 1\%.

\spara{Models and Deployments} We use three models with different sizes and architectures: Qwen 2.5 72B W16A16, Qwen 3.5 27B W8A8, and Muse Spark 816B W4A16.
We consider Continuous Batching~\cite{orca,saarthi} and Disaggregated Prefill~\cite{saarthi, distserve} inference and fine-tuning training with LoRA.
Table~\ref{tab:model-deployments} shows the distribution strategy for these deployments.

\begin{table}[t]
  \centering
  \small
  \renewcommand{\arraystretch}{1.15}
  \setlength{\tabcolsep}{3pt}
  \begin{tabular*}{\columnwidth}{@{\extracolsep{\fill}}lccc@{}}
    \toprule
    Model & \shortstack{Cont. Batching} & \shortstack{Disagg. Prefill} & Training \\
    \midrule
    Qwen 2.5 72B & TP4/DP1/PP1 & TP2/DP1/PP1 & FSDP8\\
    Qwen 3.5 27B & TP2/DP1/PP1 & TP1/DP1/PP1 & FSDP8\\
    Muse Spark 816B & EP8/DP8/PP2 & EP8/DP8/PP1 & N/A\\
    \bottomrule
  \end{tabular*}
  \caption{No. of GPUs in distribution strategies. Muse is used only for inference, not training. 
  }
  \label{tab:model-deployments}
\end{table}

\spara{Algorithm} We use the Strassen-Winograd (S-W) algorithm~\cite{winograd1971} and choose the fastest of 1- and 2-level variants.
Table~\ref{tab:gemm-shapes-strassen-levels} shows the fastest recursion level for all matmuls.

\spara{Baselines} We evaluate fused and non-fused sub-cubic matmul kernels against FlashInfer 0.7.0~\cite{flashinfer} kernels.
We evaluate end-to-end times against vLLM and PyTorch FSDP.

\spara{Dataset} We use widely used datasets for end-to-end evaluations and they are mentioned in their respective sections.

\begin{figure*}[t]
  \centering
  \begin{subfigure}[t]{0.337405\textwidth}
    \centering
    \includegraphics[width=\linewidth]{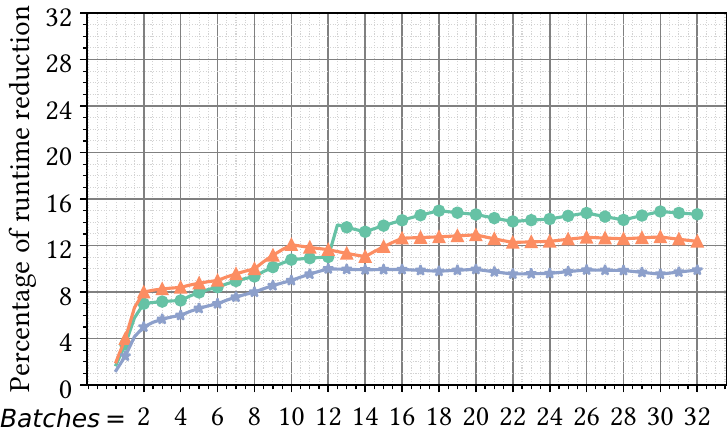}\par
    \caption{Only Matmuls}
    \label{fig:eval:matmul-kernels}
  \end{subfigure}
  \begin{subfigure}[t]{0.32\textwidth}
    \centering
    \includegraphics[width=\linewidth]{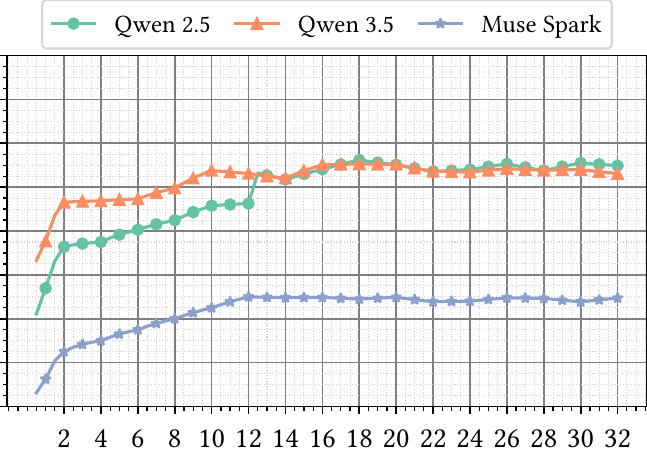}\par
    \caption{Matmul with SwiGLU and Quantization}
    \label{fig:eval:fused-act-quant}
  \end{subfigure}
  \begin{subfigure}[t]{0.32\textwidth}
    \centering
    \includegraphics[width=\linewidth]{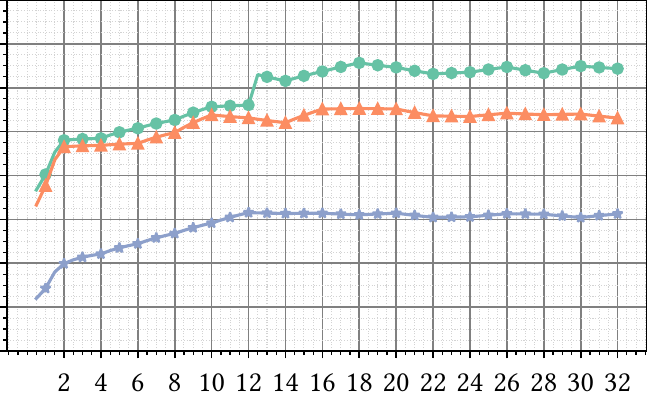}\par
    \caption{Matmul with Communication}
    \label{fig:eval:comm-overlapping}
  \end{subfigure}
  \caption{Performance improvement of sub-cubic kernels over FlashInfer in disaggregated prefill for one MLP or MoE block for several batch sizes with 512 tokens per batch.
  For the MoE model we assume balanced token routing to experts.
  \label{fig:eval:kernels}}
\end{figure*}

\begin{figure}[t]
  \centering
  \includegraphics[width=0.9\linewidth]{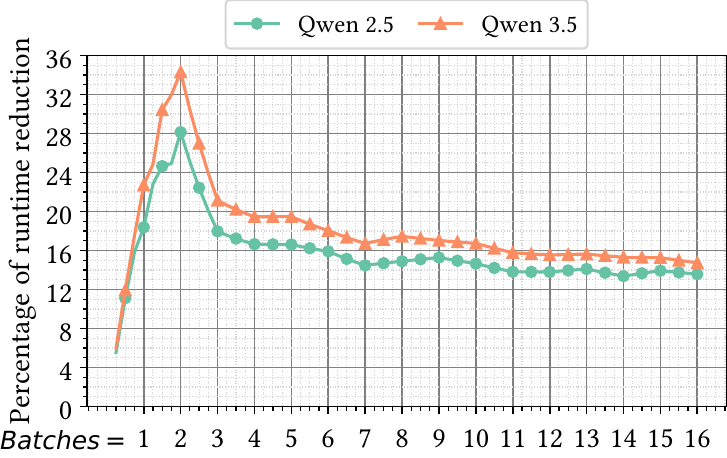}\par
  \caption{Performance improvement of overlapped MLP sub-cubic kernels with AllGather over PyTorch FSDP.}
  \label{fig:eval:fsdp-kernels}
\end{figure}
\begin{table*}[t]
  \centering
  \small
  \renewcommand{\arraystretch}{1.15}
  \setlength{\tabcolsep}{5pt}
  \begin{tabular}{l*{9}{c}}
    \toprule
    \multirow{3}{*}{Dataset}
      & \multicolumn{3}{c}{Qwen 2.5 72B W16A16}
      & \multicolumn{3}{c}{Qwen 3.5 27B W8A8}
      & \multicolumn{3}{c}{Muse Spark 816B W4A16} \\
    \cmidrule(lr){2-4}\cmidrule(lr){5-7}\cmidrule(l){8-10}
      & \multicolumn{2}{c}{\shortstack{Cont. Batching}}
      & \multicolumn{1}{c}{\shortstack{Disag. Prefill}}
      & \multicolumn{2}{c}{\shortstack{Cont. Batching}}
      & \multicolumn{1}{c}{\shortstack{Disag. Prefill}}
      & \multicolumn{2}{c}{\shortstack{Cont. Batching}}
      & \multicolumn{1}{c}{\shortstack{Disag. Prefill}} \\
    \cmidrule(lr){2-3}\cmidrule(lr){4-4}
    \cmidrule(lr){5-6}\cmidrule(lr){7-7}
    \cmidrule(lr){8-9}\cmidrule(l){10-10}
      & \multicolumn{1}{c}{TTFT} & \multicolumn{1}{c}{TBT} & \multicolumn{1}{c}{TTFT}
      & \multicolumn{1}{c}{TTFT} & \multicolumn{1}{c}{TBT} & \multicolumn{1}{c}{TTFT}
      & \multicolumn{1}{c}{TTFT} & \multicolumn{1}{c}{TBT} & \multicolumn{1}{c}{TTFT} \\
    \midrule
    ShareGPT
      & 20\% & 8.1\% & 23\%
      & 20\% & 10\%  & 24\%
      & 10\% & 6.2\% & 15\% \\
    LMSYS-Chat-1M
      & 21\% & 7.8\% & 25\%
      & 22\% & 8.2\% & 28\%
      & 14\% & 5.0\% & 16\% \\
    LongBench
      & 18\% & 8.2\% & 19\%
      & 19\% & 9.1\% & 22\%
      & 13\% & 5.4\% & 19\% \\
    LooGLE
      & 22\% & 6.5\% & 27\%
      & 23\% & 8.2\% & 26\%
      & 14\% & 6.5\% & 20\% \\
    \bottomrule
  \end{tabular}
  \caption{Reduction in P90 in time-to-first-token (TTFT) and time-between-tokens (TBT) for over vLLM for continuous batching with batch size 128 and disaggregated prefill with maximum total tokens per batch of 16384.}
  \label{tab:inference-performance-improvement}
\end{table*}
\begin{table*}[t]
  \centering
  \small
  \renewcommand{\arraystretch}{1.15}
  \setlength{\tabcolsep}{3pt}
  \begin{tabular*}{\textwidth}{@{\extracolsep{\fill}}l*{9}{r}@{}}
    \toprule
    \multirow{2}{*}{Dataset}
      & \multicolumn{3}{c}{Qwen 2.5 72B}
      & \multicolumn{3}{c}{Qwen 3.5 27B}
      & \multicolumn{3}{c}{Muse Spark 816B} \\
    \cmidrule(lr){2-4}\cmidrule(lr){5-7}\cmidrule(l){8-10}
      & vLLM & SubCubic-LLM & Diff
      & vLLM & SubCubic-LLM & Diff
      & vLLM & SubCubic-LLM & Diff \\
    \midrule
    GPQA-Diamond~\cite{rein2024gpqa}
      & 50.51 & 49.49 & \textcolor{red}{$-1.02$}
      & 78.79 & 79.8 & \textcolor{green!50!black}{$+1.01$}
      & 89.00 & 87.60 & \textcolor{red}{$-1.40$} \\
    IFBench~\cite{pyatkin2025generalizing}
      & 39.00 & 39.00 & 0.00
      & 44.00 & 46.33 & \textcolor{green!50!black}{$+2.33$}
      & 76.00 & 76.90 & \textcolor{green!50!black}{$+0.90$} \\
    LiveCodeBench5~\cite{jain2024livecodebench}
      & 43.22 & 42.27 & \textcolor{red}{$-0.95$}
      & 72.61 & 71.14 & \textcolor{red}{$-1.47$}
      & 80.10 & 80.40 & \textcolor{green!50!black}{$+0.30$} \\
    MMLU-Redux~\cite{gema2024mmlu}
      & 87.00 & 86.30 & \textcolor{red}{$-0.70$}
      & 93.20 & 93.60 & \textcolor{green!50!black}{$+0.40$}
      & 95.31 & 95.92 & \textcolor{green!50!black}{$+0.61$} \\
    MMLU-Pro~\cite{wang2024mmlu}
      & 72.45 & 71.98 & \textcolor{red}{$-0.47$}
      & 84.56 & 84.52 & \textcolor{red}{$-0.04$}
      & 94.60 & 93.45 & \textcolor{red}{$-1.15$} \\
    \bottomrule
  \end{tabular*}
  \caption{\small Accuracy of vLLM, \sysname{}, and their difference with continuous batching and temperature zero on five datasets.}
  \label{tab:inference-accuracy}
\end{table*}

\begin{table*}[t]
  \centering
  \small
  \renewcommand{\arraystretch}{1.15}
  \setlength{\tabcolsep}{3pt}
  \begin{minipage}[t]{0.40\textwidth}
    \vspace{0pt}
    \centering
    \begin{tabular*}{\linewidth}{@{\extracolsep{\fill}}lcc@{}}
      \toprule
      Dataset & \shortstack{Qwen 2.5 72B} & \shortstack{Qwen 3.5 27B} \\
      \midrule
      OpenMath-1M & 12\% & 9\% \\
      CommitPackFT & 11\% & 10\% \\
      NuminaMath-CoT & 10\% & 11\%\\
      \bottomrule
    \end{tabular*}
    \caption{\small Reduction in training step time of \sysname{} over PyTorch.}
    \label{tab:lora-performance-improvement}
  \end{minipage}
  \hfill
  \begin{minipage}[t]{0.58\textwidth}
    \vspace{0pt}
    \centering
    \begin{tabular*}{\linewidth}{@{\extracolsep{\fill}}l*{6}{c}@{}}
      \toprule
      \multirow{2}{*}{Dataset}
        & \multicolumn{3}{c}{\shortstack{Qwen 2.5 72B}}
        & \multicolumn{3}{c}{\shortstack{Qwen 3.5 27B}} \\
      \cmidrule(lr){2-4}\cmidrule(l){5-7}
        & \shortstack{PyTorch} & \shortstack{SubCubic} & Diff
        & \shortstack{PyTorch} & \shortstack{SubCubic} & Diff \\
      \midrule
      OpenMath-1M & 35\%    & 34\% & \textcolor{red}{$-1.00$} & 41\% & 42\% & \textcolor{green!50!black}{$+1.00$} \\
      CommitPackFT & 52\%   & 50\% & \textcolor{red}{$-2.00$} & 68\% & 67\% & \textcolor{red}{$-1.00$} \\
      NuminaMath-CoT & 35\% & 34\% & \textcolor{red}{$-1.00$} & 40\% & 43\% & \textcolor{green!50!black}{$+3.00$}\\
      \bottomrule
    \end{tabular*}
    \caption{\small Final validation accuracy after 1 training epoch on three datasets.}
    \label{tab:openmath-accuracy}
  \end{minipage}
\end{table*}

\begin{table}[t]
  \centering
  \small
  \renewcommand{\arraystretch}{1.15}
  \setlength{\tabcolsep}{3pt}
  \begin{tabular*}{\columnwidth}{@{\extracolsep{\fill}}lrrrr@{}}
    \toprule
    \multirow{2}{*}{Dataset}
      & \multicolumn{2}{c}{Qwen 3.5 27B}
      & \multicolumn{2}{c}{Muse 816B} \\
    \cmidrule(lr){2-3}\cmidrule(l){4-5}
      & \multicolumn{1}{c}{\shortstack{CB}} & \multicolumn{1}{c}{\shortstack{Disagg. P}}
      & \multicolumn{1}{c}{\shortstack{CB}} & \multicolumn{1}{c}{\shortstack{Disagg. P}} \\
    \midrule
    ShareGPT      & 80\% & 100\% & 54\% & 70\% \\
    LMSYS-Chat-1M & 75\% & 100\% & 59\% & 75\% \\
    LongBench     & 74\% & 100\% & 61\% & 84\% \\
    LooGLE        & 73\% & 100\% & 53\% & 76\% \\
    \bottomrule
  \end{tabular*}
  \caption{Percentage of matmul operations with a number of rows more than or equal to 128 during continuous
    batching (CB) and disaggregated prefill (Disagg. P).}
  \label{tab:continuous-batching-gemm-counts}
\end{table}

\subsection{Inference Evaluation}
\label{sec:infer}
We now evaluate latency reduction in inference and the effect on accuracy due to the S-W algorithm.
We integrate sub-cubic kernels for all matmuls in Table~\ref{tab:gemm-shapes-strassen-levels}.

\subsubsection{Kernel Evaluation}
Figure~\ref{fig:eval:kernels} shows kernel-level results on one MLP or MoE block to evaluate sub-cubic kernels with activation and quantization fusion and communication overlapping.
We use random input and output values for different batch sizes (B) with sequence length (S) per batch set to 512, leading to $B\times 512$ tokens per matmul and disaggregated prefill deployment.
These kernels compute input-sum for input activations and assumes input-sum weights are cached in reclaimable buffer on GPU.
While we compare against FlashInfer, the focus is to show that all sub-cubic kernel optimizations are effective and can provide the same ideal performance as well-optimized cubic kernels.

\spara{Sub-Cubic Kernels}
Figure~\ref{fig:eval:matmul-kernels} shows that S-W kernels' reduction in runtime over FlashInfer's cubic kernels ranges from 2\% at 512 tokens to 15\% at 16384 tokens for disaggregated prefill.
The improvement increases and then plateaus near the theoretical maximum.
Since Qwen 2.5 uses 2 levels for MLP2, it has higher improvement than Qwen 3.5.
Since tokens are divided among experts in an MoE, each matmul per expert is smaller leading to lower improvements in Muse Spark.
The improvement at small tokens is because input-sum of weights is already available, otherwise computing input-sum weights would lead to maximum 5\% overhead at 512 tokens.

\spara{Fused SwiGLU and Quantization} Figure~\ref{fig:eval:fused-act-quant} shows that fusing SwiGLU and quantizations in sub-cubic kernels provides up to a 23\% speedup.
FlashInfer does not fuse dense matmul with SwiGLU and quantization for \texttt{bf16} and \texttt{fp8} on Hopper but it does fuse SwiGLU for MoE \texttt{bf16}.
Thus, the improvements of Qwen 2.5 and Qwen 3.5 are higher than Muse's and Muse's results are the same as the previous case.
This shows the capability of our fusion techniques for sub-cubic kernels.

\spara{Communication Overlapping} Figure~\ref{fig:eval:comm-overlapping} shows that overlapping of communication with fused sub-cubic matmul kernels provides up to a 26\% speedup over FlashInfer.
FlashInfer can overlap \texttt{bf16} dense matmuls with AllReduce and MoE with AllToAll but does this by partitioning SMs among matmul and communication kernels.
Therefore, the speedups of Qwen 2.5 and Muse are higher than in the previous case as our communication warp specialization technique is more effective.
However, since Qwen 3.5 with TP1 has no communication, the results are the same and are shown for completeness.



\subsubsection{End-to-End Evaluation}
\label{sec:eval:inference-accuracy}
We use these four datasets to evaluate latency reduction: ShareGPT~\cite{sharegpt}, LMSYS-Chat-1M~\cite{zheng2023lmsyschat1m}, LongBench~\cite{bai2024longbench}, and LooGLE~\cite{li2023loogle}.
Table~\ref{tab:inference-performance-improvement} shows the reduction in time-to-first-token (TTFT) and time-between-tokens (TBT) for the 90th percentile of requests by \sysname{} over vLLM for continuous batching and disaggregated prefill.
TTFT is the runtime of prefill requests and TBT is the runtime of each decode token.
\sysname{} reduces P90 TTFT by up to 23\% and TBT by 10\% in continuous batching and P90 TTFT by up to 28\% in disaggregated prefill.
The reduction in TTFT is significantly higher than that for TBT because prefill runs larger matmul sizes than decode.
Moreover, the reduction in TTFT in disaggregated prefill is higher than in continuous batching because continuous batching uses lower batch sizes to prevent degradation in TBT latency.
Moreover, these improvements are higher than per MLP/MoE block improvements because this experiment applies sub-cubic kernels to other matmuls like attention's QKV and output projection.

\spara{Accuracy Evaluation}
Since the S-W algorithm has error over the cubic algorithm, the output of \sysname{} can differ compared to the cubic algorithm.
We evaluate the accuracy on five datasets: GPQA-Diamond~\cite{rein2024gpqa}, IFBench~\cite{pyatkin2025generalizing}, LiveCodeBench5~\cite{jain2024livecodebench}, MMLU-Pro~\cite{wang2024mmlu}, and MMLU-Redux~\cite{gema2024mmlu}.
Table~\ref{tab:inference-accuracy} reports accuracy changes from $-1.47\%$ to $+2.33\%$, indicating low differences for models trained with cubic matmul.
Greedy decoding still picks the same token if small numerical errors do not change which token scores highest, but sampling can pick a different token.
Qwen 2.5's generally larger accuracy drops than Qwen 3.5's and Muse's are due to its larger matmul sizes and level-2 S-W recursion in MLP2 matmul, which can amplify rounding error.

\spara{Performance Analysis} Table~\ref{tab:continuous-batching-gemm-counts} shows the proportion of matmuls where the number of rows was more than or equal to the cubic cutoff of 128.
Since the MoE architecture distributes tokens over all experts, Muse has a lower proportion of matmuls where rows are more than 128 than Qwen 3.5.
Moreover, the higher batch sizes of disaggregated prefills lead to a larger number of rows than in continuous batching.

\subsection{Fine-Tuning Training Evaluation}
\label{sec:eval:train}
We now evaluate LoRA fine-tuning training on Qwen 3.5 and Qwen 2.5 on kernel performance, training time, and accuracy against PyTorch FSDP~\cite{fsdp}.
We use diverse datasets: OpenMath~\cite{toshniwal2024openmath}, CommitPackFT~\cite{muennighoff2023octopack}, and NuminaMath-CoT~\cite{numina_math_datasets}.

\spara{Overlapped Matmul and AllGather} Figure~\ref{fig:eval:fsdp-kernels} shows that the runtime reduction of the S-W kernels over PyTorch FSDP increases with tokens to 34\% then stabilizes at 15\%.
In addition to the improvement of the S-W kernels, the extra improvement comes from effective overlapping of matmuls with AllGather of MLP weights because our communication warp specialization is more effective in overlapping than using PyTorch's multiple streams approach.
We do not show individual kernel results separately for training because matmul shapes in forward and backward passes are the same as in inference.

\spara{End-to-End Training} Table~\ref{tab:lora-performance-improvement} shows that 1 epoch of training is up to 12\% faster than with PyTorch FSDP using \sysname{} due to the kernel-level improvements.
Also, Table~\ref{tab:openmath-accuracy} shows the difference in final validation accuracy is within noise and thus shows that LLMs are resistant to the matmul algorithm.

\subsection{Other Strassen Algorithms}
We used \sysname{} to run other Strassen-like algorithms, i.e. the Strassen algorithm~\cite{Strassen1969} 
and Alternative Basis Strassen~\cite{abs-strassen}, in both inference and training scenarios.
We found that these algorithms exhibit similar runtime and accuracy to the S-W algorithm because \sysname{} can reduce error on quantized input- and output-sums and apply fusion and overlapping optimizations on all algorithms.

\section{Related Work}

\spara{Practical Sub-Cubic Matmul}
Several sub-cubic matmul algorithms have reduced the arithmetic complexity~\cite{Strassen1969,winograd1971,pan1978,BINI1979234,doi:10.1137/0210032,doi:10.1137/0211038,COPPERSMITH1990251,10.1145/2608628.2608664,abs-strassen,Fawzi2022,alman2025asymmetry}, with the best known bound of $O(n^{2.371177})$~\cite{dupont2026exponent}.
However, a lot of these algorithms are difficult to efficiently run on parallel hardware.
Therefore, a lot of parallel implementation work focuses on improving Strassen variants on CPUs and GPUs~\cite{10.1145/2688500.2688513, 7877137,strassen-gpu,strassen-winograd-gpu,subcuber-pldi26}.
However, unlike \sysname{}, these works do not focus on efficient implementations in an LLM system, i.e., they do not implement efficient fusion of activations and quantization and communication overlapping.

\spara{Communication-Computation Overlap}
CoCoNet~\cite{coconet}, Flux~\cite{flux}, and TileLink~\cite{tilelink} implement efficient matmul and communication overlapping in dense model layers exclusively using SM partitioning or kernel fusion.
Comet~\cite{comet} and DeepGeMM~\cite{deepgemm} with DeepEP~\cite{deepep} provide efficient overlap for MoE computation and communication using SM partitioning.
ParallelKittens~\cite{parallelkittens} provides reusable primitives for overlapped multi-GPU kernels for either SM partitioning or kernel fusion.
However, all of these systems use cubic matmul algorithms and do not use a specialized communication warp.
In contrast, \sysname{} describes a non-blocking warp specialization overlapping technique specifically designed to improve the overlapping of sub-cubic matmul algorithms with communication operations.
Communication-optimal parallel Strassen algorithms~\cite{10.1145/2312005.2312044} minimize data movement on a per matmul operation level, whereas distribution strategies of LLMs are globally different.

\spara{End-to-End Optimized Inference}
TensorRT-LLM~\cite{tensorrt-llm} and FlashInfer~\cite{flashinfer} are widely used production-grade systems for optimized inference.
While these have some support for activation and quantization fusion using NVIDIA CUTLASS's Epilogue Visitor Trees~\cite{10.1145/3620666.3651369}, they are not widely applicable to both MoE and dense models on recent architectures like NVIDIA Hopper and at both prefill and decode batch sizes.
In contrast, \sysname{} supports all fusions for sub-cubic matmuls and is widely applicable to both MoE and dense models and at prefill and decode batch sizes.
MPK~\cite{cheng2026mpk} and Mirage~\cite{wu2025mirage} compile tensor programs by applying algebraic transformations into persistent, SM-level task graphs that combine computation and communication and address cross-operator dependencies.
MeldKernel~\cite{he2026taming} enables cross-SM kernel fusion for dynamic workloads through fine-grained SM cooperation and just-in-time reduction.
These techniques are complementary to sub-cubic matmuls.

\spara{Optimized Training}
GPipe~\cite{huang2019gpipe}, PipeDream~\cite{narayanan2019pipedream},  Megatron-LM~\cite{narayanan2021efficient}, DualPipe~\cite{deepseek2025v3}, and Zero Bubble~\cite{qi2024zero} are optimized training systems using efficient pipeline schedules.
ZeRO~\cite{rajbhandari2019zero} and PyTorch FSDP~\cite{fsdp} optimize training by doing aggressive sharding across GPUs.
MegaScale-MoE~\cite{jin2025megascale} improves production MoE training and LoRAFusion~\cite{zhu2026lorafusion} optimizes LoRA computation.
These optimizations are complementary to \sysname{}, which reduces matmul arithmetic using sub-cubic algorithms and adapts quantization, fusion, and communication overlap to their additional dependencies.

\section{Conclusion}

Strassen-like sub-cubic matmul algorithms have recently gained high-performance kernels for quantized types.
However, realizing their full gains over cubic matmul in LLM training and inference requires addressing numerical error and complex operator dependencies.
\sysname{} addresses these challenges through quantization-aware summation, advanced fusion, communication overlap, and input-sum weight caching.
Our results demonstrate substantial speedups over optimized cubic systems and show that advanced matmul optimizations also apply to sub-cubic algorithms.

\bibliographystyle{plain}
\bibliography{paper}

\end{document}